\documentclass[pdflatex,sn-nature]{sn-jnl}
\usepackage{graphicx}
\usepackage{amsmath,amssymb,amsfonts}
\makeatletter\@fleqnfalse\makeatother
\usepackage{amsthm}
\usepackage{xcolor}
\usepackage{algorithm}
\usepackage{algpseudocode}
\newtheorem{theorem}{Theorem}
\newtheorem{proposition}[theorem]{Proposition}
\newcommand{\Y}{\mathbf{Y}}
\newcommand{\U}{\mathbf{U}}
\newcommand{\D}{\mathbf{d}}
\newcommand{\Sh}{\mathcal{S}_\tau}

\begin{document}

\renewcommand\textfraction{.07}
\title{Bringing Back State to State-Space Models}

\author*[1]{\fnm{Po-Han} \sur{Chiang}}\email{phc@nycu.edu.tw}

\affil[1]{\orgname{National Yang Ming Chiao Tung University}}

\abstract{%
The state of linear diagonal state-space models (SSMs) is called an illusion because, with parallel training and a fixed depth, they cannot track the state of a non-solvable group. The Parallelized Hierarchical Connectome (PHC) framework gives any diagonal SSM a connectome in a Multi-Transmission Loop. With a synaptic delay, finitely many iterations make parallel training exactly equivalent to serial deployment of the same weights. In seven of eight architectures, PHC models with one layer learn the word problem of $A_5$ and extrapolate to $2$--$32$ times the training length, which multi-layer base models and transformers do not. On local $A_5$, the same models reach $64$ times, where base models need several layers and transformers still fail. On real data every PHC model has a lower rotation error on quadrotor flight and a higher Matthews correlation coefficient in gene finding than its base model. Overall, the PHC framework brings state back to diagonal SSMs while keeping the parallel scan.}

\maketitle

\noindent\textit{This work has been submitted to the IEEE for possible publication. Copyright may be transferred without notice, after which this version may no longer be accessible.}

\medskip

Many sequence tasks require tracking the state of a system from a stream of events, in its simplest form the word
problem of a finite group, which asks for every prefix product $g_1 \cdots g_t$ of group elements $g_1, \dots,
g_T$~\cite{illusion}. A recurrent network with a dense nonlinear transition, such as the Elman network or the LSTM,
can represent the word problem of any finite group with one layer, but it is trained serially~\cite{elman,lstm,illusion}.
State-space models (SSMs) such as LRU, S5, S6, Mamba, LinOSS-IM, D-LinOSS and LrcSSM give up the dense transition, so
that every unit of a layer has its own recurrence and scans solve the whole sequence in
parallel~\cite{lru,s5,mamba,linoss,dlinoss,lrcssm}. At logarithmic precision, layers with a linear diagonal recurrence
lie in $\mathsf{TC}^0$~\cite{illusion,chencircuit}, so unless $\mathsf{TC}^0 = \mathsf{NC}^1$, a fixed number of them
cannot track the state of a non-solvable group, such as the alternating group $A_5$, at every
length~\cite{barrington,illusion}. Transformers are bound in the same way, and multi-layer models fit the training
length through shortcuts that do not carry over to longer sequences~\cite{illusion,liu,merrillsab,listate,deletang}.

Existing remedies change either the transition or the solver. Non-diagonal transitions track non-solvable groups but
replace the diagonal layer of the architecture~\cite{deltaproduct,rwkv7,pdssm,slice}. Parallel solvers for nonlinear
recurrences use Newton iterations, which cost $O(n^3)$ work per position for a dense coupling of $n$ units,
approximate the Jacobian or restrict the cell to be diagonal~\cite{deer,elk,pararnn}; fixed-point RNNs iterate a
diagonal recurrence under a contraction condition~\cite{fprnn}, and implicit SSMs make every step an implicit
equation, solved approximately in training and again at every token in deployment~\cite{implicit}. None of these
methods adds a nonlinear recurrence among the units of the existing diagonal architectures, keeps their blocks and trains
exactly the model that is deployed serially.

\begin{figure}[tp]
\centering
\includegraphics[width=\textwidth]{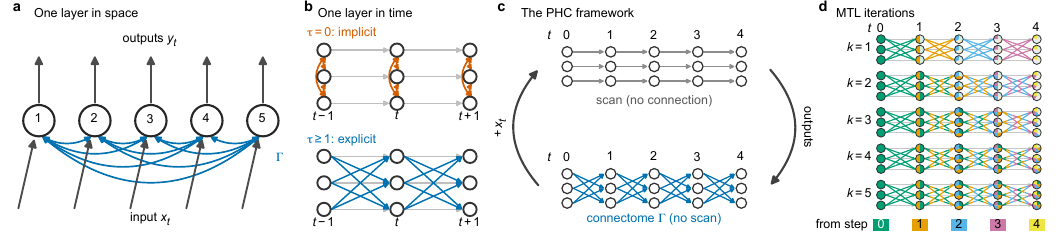}
\caption{\textbf{A synaptic delay makes the connectome trainable in parallel, and the parallel solution is the serial model.}
\textbf{a}, One layer in space. The connectome $\Gamma$ (blue arrows) joins the units of the layer, and every connection has a synaptic delay $\tau \ge 1$.
\textbf{b}, The same layer in time. Every unit has the diagonal recurrence of its architecture (grey arrows), computed by one scan. With $\tau = 0$ (orange) a unit reads the outputs of the same step, so every step is an implicit equation. With $\tau \ge 1$ (blue) it reads earlier outputs, and the step is explicit.
\textbf{c}, The Multi-Transmission Loop (MTL) of the PHC framework~\cite{phcssm} ($\tau = 1$). The scan runs every unit over the whole sequence (top), the connectome then acts between the units from every step to the next (bottom), and its output, added to the input $x_t$, enters the next scan.
\textbf{d}, Iterations of the MTL ($\tau = 1$), one per row. Colours give the step whose information a slice of a unit holds, and pale slices are not yet complete. Iteration $k$ equals the serial model on the first $k\tau$ steps, and $\lceil T/\tau \rceil$ iterations give that model and its gradient for any weights (Theorem~\ref{thm:exact}).}\label{fig:concept}
\end{figure}

This paper adds the missing recurrence as an intra-layer connectome, dense connections that feed the outputs of a layer
back into its diagonal recurrence through the computation that each architecture already applies between layers
(Fig.~\ref{fig:concept}a). Lateral connections of this kind defined early recurrent networks~\cite{hopfield,elman}, and
parallel training removed them~\cite{qrnn}. The Parallelized Hierarchical Connectome (PHC)
framework~\cite{phcssm,urchin} restores them with its Multi-Transmission Loop (MTL), which alternates the connectome
among the units with the scan of the diagonal recurrence over the whole sequence. An existing architecture carrying
this connectome is named for it, so PHC-LRU is the LRU block with a connectome and its base model is the same block
without one. Here every connection of the
connectome has a synaptic delay of at least one step, as transmission across a chemical synapse does~\cite{sabatini},
so the connectome input at each step depends only on earlier outputs, every step is explicit and the serial model
evaluates each token once (Fig.~\ref{fig:concept}b). With a synaptic delay of $\tau$ steps, after
$\lceil T/\tau \rceil$ iterations of the MTL the parallel solution equals the serial model, with the same gradient, for
any weights and without any contraction assumption (Fig.~\ref{fig:concept}c,d and Theorem~\ref{thm:exact}). Without a
synaptic delay every step becomes an implicit equation, as a delay-free loop does in a digital filter~\cite{mitra}.

When the state depends on the whole prefix, the exact parallel solution needs $\lceil T/\tau \rceil$ sequential
iterations of the MTL, each a scan over the whole sequence, and is then not faster than serial training. However, when
the state depends only on recent tokens, a fixed number of iterations suffices at every length. The connectome is
tested on four tasks in eight architectures, the seven above and LrcSSM-BN, a second block of the LrcSSM cell. On the
word problem of $A_5$, one layer with the connectome learns from short sequences and extrapolates beyond them in seven of
the eight, which base models and transformers with up to nine layers do not. On
local $A_5$, where a reset bounds the span of the state, a fixed number of iterations tracks the group far beyond the
training length at a training cost below that of serial training, while base models need four to eight layers where they learn at all, and transformers fail at every depth. In rotation tracking from a gyroscope and in gene finding, whose
annotation follows a grammar of latched states, the connectome improves on the base model matched in parameters.

\section*{Results}

\subsection*{A synaptic delay makes the parallel solution the serial model}

\begin{figure}[tp]
\centering
\includegraphics[width=\textwidth]{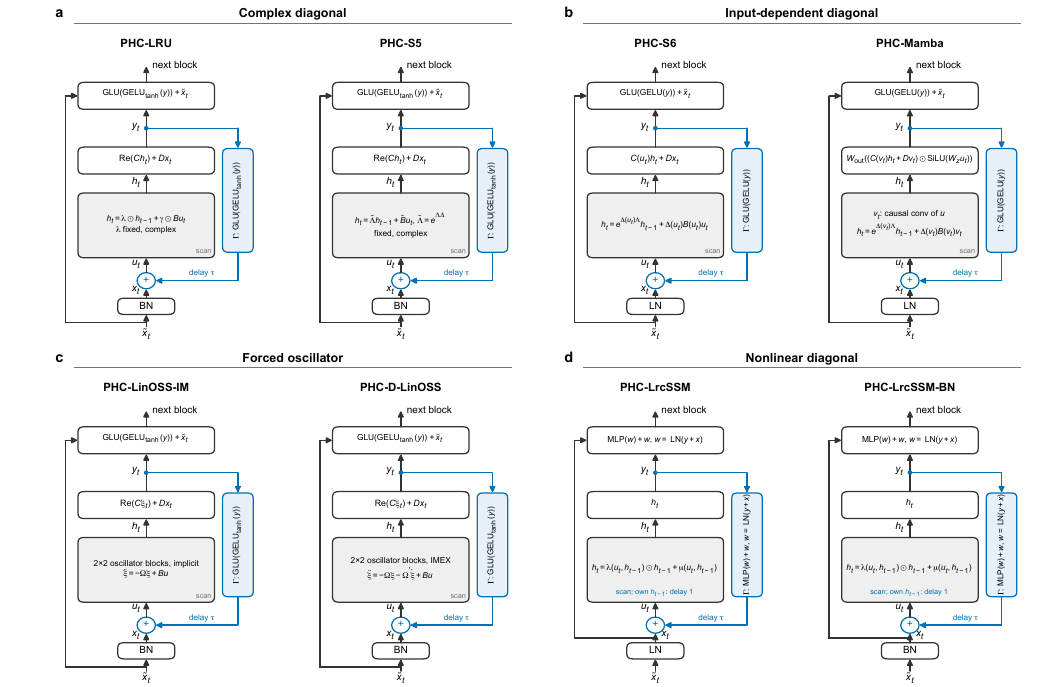}
\caption{\textbf{The PHC block of every architecture.} Black, the block of the architecture as in the code used here, whose diagonal recurrence (grey) is computed by one scan. Blue, the connectome, whose output is added to the normalized input $x_t$ after a synaptic delay $\tau$ (equation~\eqref{eq:nmi-layer}). The connectome has the form of the computation between layers, with its own parameters.
\textbf{a}, Complex diagonal, LRU and S5~\cite{linoss}.
\textbf{b}, Input-dependent diagonal, S6 and Mamba~\cite{logncde}.
\textbf{c}, Forced oscillator, LinOSS-IM and D-LinOSS~\cite{linoss,dlinoss}.
\textbf{d}, Nonlinear diagonal, LrcSSM and LrcSSM-BN, the same block with batch normalization in place of layer normalization on the block input~\cite{lrcssm}. }\label{fig:arch}
\end{figure}

The official block of each architecture couples the units of a layer only through its recurrence, and the eight
architectures fall into four families by the form of that recurrence, a fixed complex diagonal in LRU and S5, an
input-dependent real diagonal in S6 and Mamba, fixed real $2 \times 2$ blocks of a forced oscillator in LinOSS-IM and
D-LinOSS, and a diagonal nonlinear one in LrcSSM and LrcSSM-BN (Methods). A computation
between layers, in six of the architectures a gated linear unit, mixes the units at each step (Fig.~\ref{fig:arch}). The PHC framework~\cite{phcssm} factorizes a layer into a diagonal core and a
connectome for communication among its units. Here the diagonal core is the official layer of each architecture, and the
connectome $\Gamma$ has the form of the computation between layers, with its own parameters; its output enters the
input of the same layer after a synaptic delay of $\tau \ge 1$ steps. With $x_t$ the normalized input of the block,
the layer computes
\begin{equation}
u_t = x_t + \Gamma(y_{t-\tau}, x_{t-\tau}), \qquad h_t = A(u_t)\,h_{t-1} + b(u_t), \qquad y_t = F(h_t, u_t, x_t),
\label{eq:nmi-layer}
\end{equation}
where the connectome term is zero for $t \le \tau$, and $A$, $b$ and $F$ are the transition, input term and output
map of the architecture. Every unit now receives a nonlinear function of the outputs of all units, and the layer is a
nonlinear recurrent network that one scan cannot solve.

Let $G$ map an input sequence to the output sequence of the layer without its connectome, which the architecture computes
with one scan, and let $\Sh$ shift a sequence by $\tau$ steps. The output sequence satisfies
$\Y = G(\D + \Sh\Gamma(\Y))$, with $\D = (x_1, \dots, x_T)$, and the Multi-Transmission Loop (MTL) of the PHC
framework starts from $\Y^{(0)} = 0$ and sets
\begin{equation}
\Y^{(k)} = G\bigl(\D + \Sh\Gamma(\Y^{(k-1)})\bigr), \qquad k = 1, \dots, K,
\label{eq:nmi-iter}
\end{equation}
so each iteration applies the connectome at every position at once and then runs the scan of the architecture
(Figs.~\ref{fig:concept}c, d and~\ref{fig:arch}). Because the layer is causal and the connectome looks at least $\tau$ steps back, iterate $k$
equals the serial model on the first $k\tau$ positions, and after $\lceil T/\tau \rceil$ iterations the whole sequence
does, for any weights and without any contraction assumption; the gradient through the iterations is that of
backpropagation through time, and a stack of layers is solved layer by layer (Theorem~\ref{thm:exact}). The product $K\tau$, where $K$ is the maximum number of iterations, is the reach of the layer, how far back a prediction sees the layer's own output. In LrcSSM,
whose cell also reads its own previous state through a synaptic delay of one step, this holds with $\tau = 1$
(Methods, Instantiations). Finite termination for $\tau = 1$ was also noted for fixed-point iterations of recurrent
networks and for Newton's method on nonlinear recurrences~\cite{wangragni,elk}; here it holds for official blocks of
existing architectures and equates parallel training with serial deployment.

In contrast, without a synaptic delay a closed instantaneous loop makes every step an implicit equation for $y_t$.
The parallel iteration then converges in general only locally and reaches the solution in finitely many iterations
only by chance, and deployment needs a solver at every token;
evaluating each token once, with the previous output as the guess, computes the layer with $\tau = 1$ instead
(Proposition~\ref{prop:singlepass}). Models built on such implicit steps solve them by iteration, with a count set by
the weights rather than by the construction, implicit language models allowing $96$ to $128$ iterations per token at
inference~\cite{implicit} and parallel Newton solvers needing up to $T$ iterations~\cite{elk}. Such solvers converge
quickly only when the dynamics contract~\cite{predictability}, and contraction works against tracking a group, since two
histories that end in different states become inseparable under a contracting loop whereas a group acts by
permutations, which keep them apart.

\subsection*{One layer with the connectome learns the word problem of $A_5$ and extrapolates}

\begin{figure}[tp]
\centering
\includegraphics[width=\textwidth]{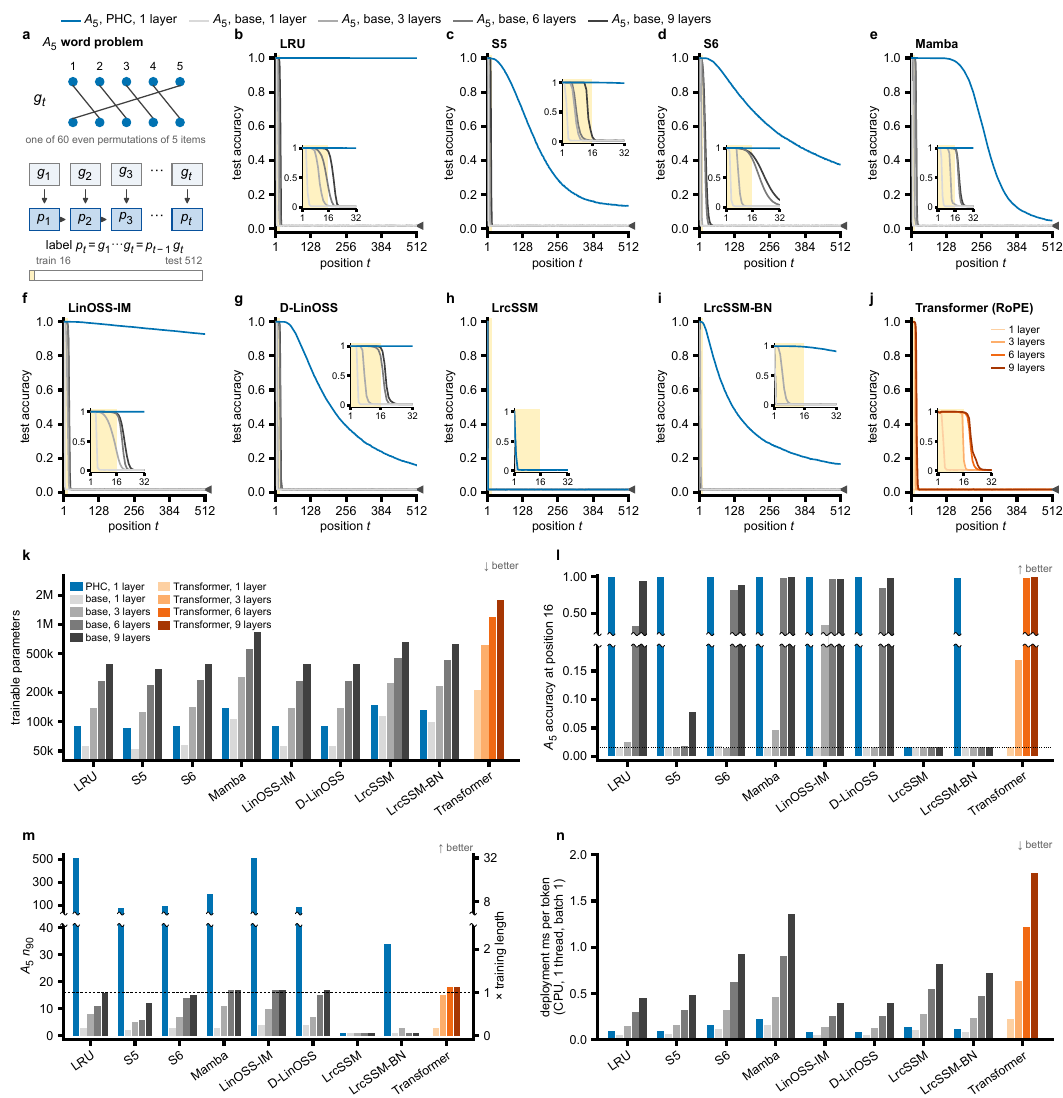}
\caption{\textbf{One layer with the connectome learns the word problem of $A_5$ from sequences of length $16$ and extrapolates; base models and transformers with up to nine layers do not.}
\textbf{a}, The task. Every token is one of the $60$ even permutations of five items, and the label at position $t$ is the prefix product $g_1 \cdots g_t$.
\textbf{b}--\textbf{i}, Test accuracy of the serial model at every position, one panel per architecture, for the PHC model with one layer (blue) and base models with $1$, $3$, $6$ and $9$ layers (grey, light to dark). Yellow shading, training length; triangle, chance ($1/60$); inset, positions $1$ to $32$.
\textbf{j}, Transformer with $1$, $3$, $6$ and $9$ layers.
\textbf{k}, Trainable parameters. \textbf{l}, Accuracy at position $16$; dotted line, chance. \textbf{m}, $n_{90}$, the longest prefix in which the accuracy at every position is at least $0.9$; dashed line, training length; right axis, multiple of the training length. The $y$ axes of \textbf{l} and \textbf{m} are broken.
\textbf{n}, Deployment time per token, serial, on one CPU thread.
Every result is the seed and learning rate with the best validation accuracy (Methods). }\label{fig:st-curves}
\end{figure}

The word problem of $A_5$ asks at every position for the product of all group elements so far, so every token changes
the state (Fig.~\ref{fig:st-curves}a). Every model is trained on sequences of length $16$ without a curriculum and
tested with the serial model on $50{,}000$ sequences of length $512$, and every architecture is compared with its own base
model under the same protocol; each result is the seed and learning rate with the best validation accuracy (Methods).
Extrapolation is measured by $n_{90}$, the length of the longest prefix in which the accuracy at every position is at least $0.9$, and a model is said to extrapolate when its $n_{90}$ is at least twice the training length. Base models do not extrapolate, and added layers do not change this. Apart from the two blocks of LrcSSM, whose base models do not learn at any depth, they reach with one layer a mean accuracy of $0.18$
to $0.27$ over positions $1$ to $16$ and are at chance at position $16$; with nine layers they reach $0.85$ to $0.999$ but an $n_{90}$ of only $12$
to $17$, and a transformer with rotary position embedding and up to nine layers reaches an $n_{90}$ of at most $18$
(Fig.~\ref{fig:st-curves}b--j, l, m). Therefore, added layers lengthen the tracked prefix to about the training length and
no further.

With the PHC framework, LRU, S5, S6, Mamba, LinOSS-IM, D-LinOSS and LrcSSM-BN
learn the task and extrapolate (Fig.~\ref{fig:st-curves}b--g, i, m). LRU and LinOSS-IM keep $n_{90} = 512$, with an
accuracy of $0.999$ and $0.928$ at position $512$, and S5, S6, Mamba, D-LinOSS and LrcSSM-BN reach an $n_{90}$ of $34$
to $201$, $2.1$ to $12.6$ times the training length. These models have $85{,}716$ to $139{,}964$ parameters, against
$350{,}868$ to $839{,}100$ for the base models with nine layers (Fig.~\ref{fig:st-curves}k). Deployed serially on one
CPU thread they take $0.083$ to $0.23$ ms per token, $0.17$ to $0.21$ times the base models with nine layers
(Fig.~\ref{fig:st-curves}n).
In contrast, LrcSSM does not learn the task. The PHC model and the base models with one to nine layers all
stay at chance, with an accuracy of $0.017$ at position $512$ against $1/60$ (Fig.~\ref{fig:st-curves}h). However, the same cell learns in LrcSSM-BN, which differs from it only in choices the published description leaves open~\cite{lrcssm} (Methods), so both are reported in the two state-tracking tasks.

However, the connectome does not make every group learnable. On $A_4$ the PHC model extrapolates to length $512$ in LRU, S5, S6,
Mamba, LrcSSM and LrcSSM-BN, while D-LinOSS reaches $n_{90} = 188$ and LinOSS-IM only $19$. On $\mathbb{Z}_5$ LRU, S6
and Mamba extrapolate to length $512$ and LrcSSM-BN to an $n_{90}$ of $38$, whereas S5, LinOSS-IM, D-LinOSS and LrcSSM fit
the training length with an $n_{90}$ of $19$ to $21$. On $A_4 \times \mathbb{Z}_5$ only S6 and Mamba extrapolate, with an $n_{90}$ of $143$ and $95$,
and LrcSSM-BN fits the training length with an $n_{90}$ of $25$.
The base models with one layer reach an $n_{90}$ of at most $31$ on these groups. These models are trained with the exact solution. Every token of $A_5$ changes the state, so the parallel solution
needs $K = T = 16$ iterations, and on one H200 GPU a training step takes $1.5$ to $3.9$ times as long as serial
training of the same model. Whether this cost belongs to the task or to the
method is tested next, by bounding how far back the state has to be tracked.

\subsection*{When a reset bounds the tracking span, ten iterations suffice at every length}

To bound how far back the state has to be tracked, the word problem of $A_5$ is extended with reset tokens, giving the task called local $A_5$. After a
reset the product starts again, and the segments between resets hold $1$ to $8$ elements at random, so the label is
local, depending only on the elements since the last reset. The span to be tracked is at most eight at
any length, whereas in the word problem of $A_5$ it grows with the length. That span is the distance the reach has
to cover, and it is what separates the tasks that follow, eight elements here, a window of $100$ samples in
rotation tracking and hundreds to thousands of base pairs in gene finding. Models are trained on sequences of length
$1{,}024$ and tested with the serial model on sequences of length $4{,}096$, and the best seed of every configuration is also tested
on $500$ sequences of length $65{,}536$ (Methods).

\begin{figure}[tp]
\centering
\includegraphics[width=\textwidth]{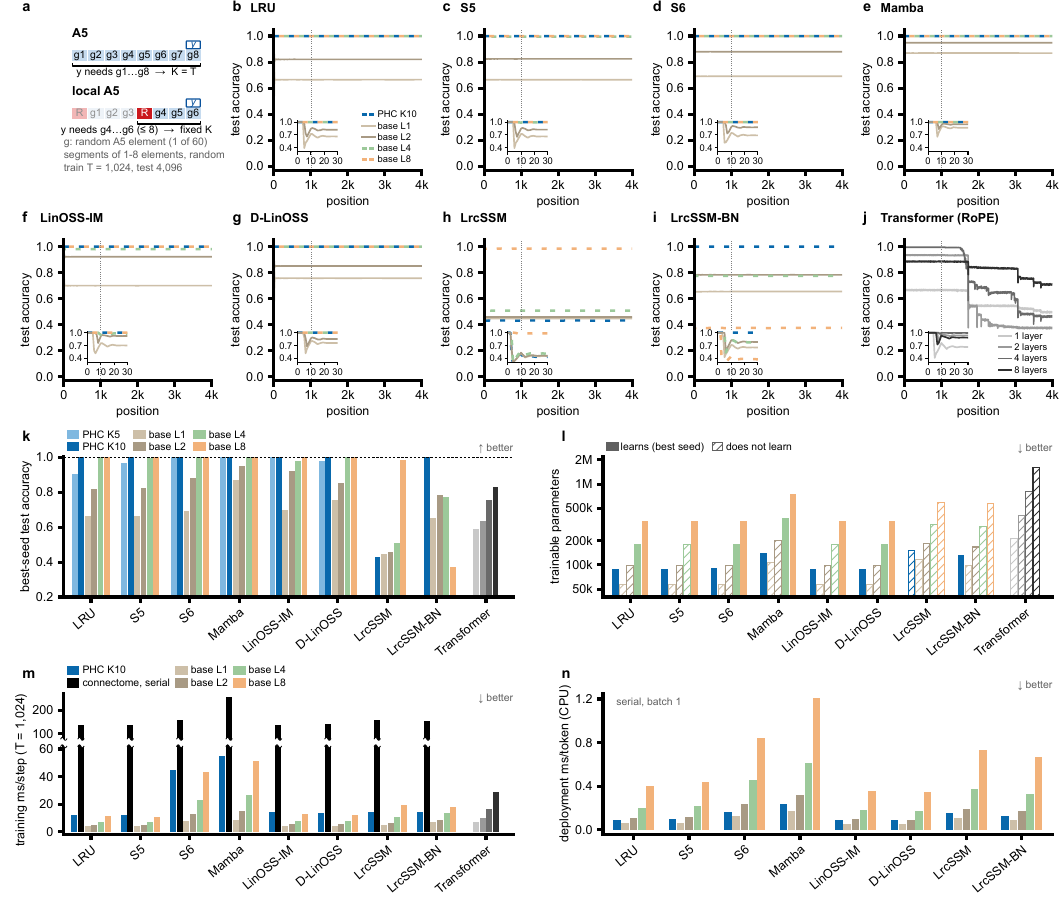}
\caption{\textbf{When a reset bounds the tracking span to eight elements, one layer with ten iterations tracks $A_5$ at every length in seven of the eight architectures and trains faster than serial training of the same model.}
\textbf{a}, The task. In $A_5$ the label depends on every earlier token, and in local $A_5$ a reset bounds the dependence to at most eight tokens.
\textbf{b}--\textbf{i}, Test accuracy of the serial model at every position, one panel per architecture, for the PHC model with $K = 10$ and base models with $1$, $2$, $4$ and $8$ layers. Dotted line, training length; inset, positions $0$ to $30$.
\textbf{j}, Transformer with $1$, $2$, $4$ and $8$ layers.
\textbf{k}, Test accuracy over all positions of the PHC model with $K = 5$ and $K = 10$ and of the base models; dashed line, $0.999$, the accuracy counted as learned. LrcSSM and LrcSSM-BN were not run with $K = 5$.
\textbf{l}, Trainable parameters; hatched, the model does not learn.
\textbf{m}, Training time per step at $T = 1{,}024$ for the PHC model with $K = 10$, the same model trained serially, and base models and transformers with $1$ to $8$ layers.
\textbf{n}, Deployment time per token, serial, on one CPU thread.
Every bar and line is the best of three seeds by validation accuracy.}\label{fig:a5r8}
\end{figure}

With ten iterations, one layer with the connectome learns local $A_5$ in seven of the eight architectures, with a test accuracy of at least $0.999999$ (Fig.~\ref{fig:a5r8}b--i), and keeps a mean accuracy of at least $0.99999$ in every block of positions up to $65{,}536$, $64$ times the training length. Ten iterations are far fewer than the $1{,}024$ that make the parallel
solution exact on a training sequence (Theorem~\ref{thm:exact}), yet the trained model, deployed serially, tracks the
state at every length. With five iterations the PHC model learns in S6, Mamba and LinOSS-IM, where it also holds to
length $65{,}536$, but not in LRU, S5 and D-LinOSS, with a test accuracy of $0.905$ to $0.978$
(Fig.~\ref{fig:a5r8}k); LrcSSM and LrcSSM-BN were not run with five iterations.

In contrast, base models need several layers. With one and two layers they reach a test accuracy of $0.65$ to $0.95$ in every block other than the official one of LrcSSM, where they stay at $0.45$ to $0.46$; with four layers LRU, S6, Mamba and D-LinOSS learn, and S5 and LinOSS-IM need eight. In
LrcSSM-BN no depth up to eight learns, and eight layers reach $0.374$ against $0.783$ for two. In LrcSSM in its
official block nothing learns at all, the base model with eight layers reaching $0.985$ and the PHC model $0.432$
(Fig.~\ref{fig:a5r8}b--i, k); this is the one architecture in which the connectome does not carry the task, and the same cell
learns once the block is changed, as on the word problem of $A_5$. The base models that learn also keep their accuracy to length $65{,}536$. A transformer with rotary position embedding comes close within the training length and falls away beyond it. With four layers it reaches an accuracy of $0.995$ over positions $1$ to $1{,}024$ and $0.758$ over all $4{,}096$, and accuracy over all positions rises with depth from $0.589$ at one layer to $0.833$ at eight, at no depth reaching the $0.999$ counted as learned (Fig.~\ref{fig:a5r8}j).

A state of fixed size receives the same update at every position, so a model that learns holds at any length. For the best seed of all $20$ configurations that learn, ten PHC and ten base, the mean accuracy varies by at most $0.0001$ between blocks of positions to $65{,}536$. The level at which a model that does not learn settles measures the span it covers, since on segments of one to eight elements a model exact up to a span of three and at chance beyond scores $0.665$ and one exact up to five scores $0.866$, which places the base models with one layer at a span of three to five and those with two layers at four to six (Fig.~\ref{fig:a5r8}b--i). A PHC model with one layer has
$89{,}948$ to $148{,}924$ parameters, $0.37$ to $0.50$ of a base model with four layers and $0.19$ to $0.26$ of one
with eight (Fig.~\ref{fig:a5r8}l).

Because ten iterations suffice at any length, the parallel solution has a fixed number of sequential steps. At
$T = 1{,}024$ a training step on one H200 GPU takes $11.8$ to $55.0$ ms, $3.5$ to $11.6$ times faster than serial
training of the same model with the connectome and $0.74$ to $1.09$ times as long as a base model with eight layers
(Fig.~\ref{fig:a5r8}m). At $T = 20{,}000$ it is $3.7$ to $12.3$ times faster than serial training and $0.82$ to $1.27$ times as long as a
base model with eight layers; trained at this length, LRU with the connectome learns in all three seeds,
the base model with eight layers in two and the one with four layers in one. Deployed serially on one CPU thread, the
PHC model takes $0.086$ to $0.24$ ms per token, $0.22$ to $0.50$ times the smallest base model that learns
(Fig.~\ref{fig:a5r8}n); in LrcSSM-BN no base model learns, and the PHC model takes $0.126$ ms per
token against $0.670$ for the base model with eight layers. In the official block of LrcSSM, where neither the base
models nor the PHC model learn, these times measure the cost of the iteration and not of a solution, the PHC model
taking $0.154$ ms per token against $0.736$ for the base model with eight layers.
On this task the cost follows the tracking span and not the length of the sequence. Whether real sequences have such a
structure is examined next.

\subsection*{In rotation tracking the connectome composes a window of turns in order}

\begin{figure}[tp]
\centering
\includegraphics[width=\textwidth]{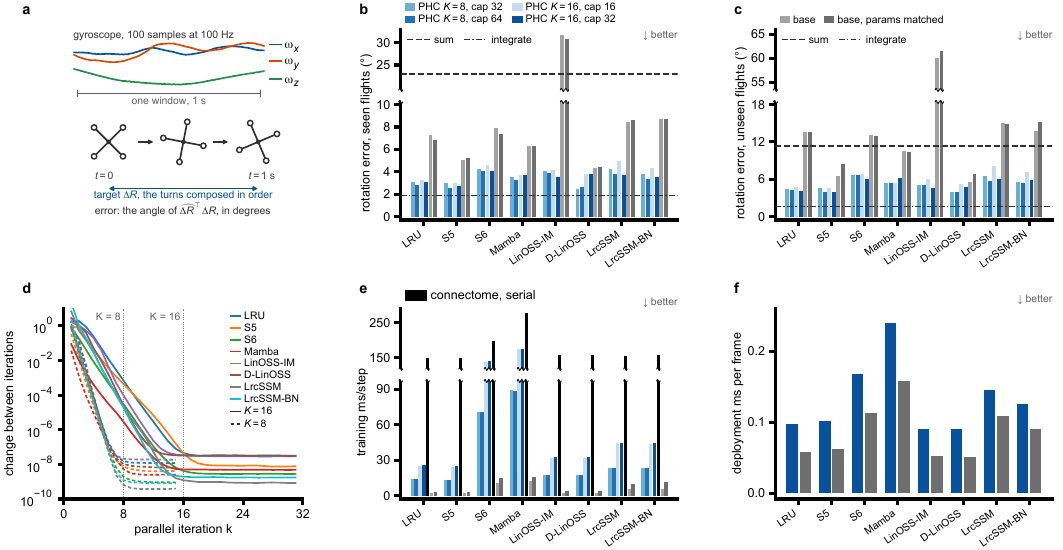}
\caption{\textbf{The connectome improves rotation tracking in every architecture.}
Rotation tracking on the Blackbird dataset~\cite{blackbird}, one layer, seed $2345$. PHC, the layer with a synaptic delay learned under a cap of $32$ or of $64$ steps with $K = 8$ iterations and under a cap of $16$ or of $32$ steps with $K = 16$; base, the same layer at its own width and widened to the parameters of the PHC model.
\textbf{a}, The task. The input is one window of the gyroscope, $1$ s at $100$ Hz, and the target is the rotation $\Delta R$ of the vehicle over that window. The error is $\lVert\log(\widehat{\Delta R}^{\mathsf{T}}\Delta R)\rVert$ in degrees.
\textbf{b}, \textbf{c}, Rotation error on the seen and the unseen flights. Reference lines, the measured rotation vectors summed without order (sum) and integrated in order (integrate), both with an oracle bias. The axis is broken.
\textbf{d}, Change between successive iterations on the unseen flights under the cap of $32$ (solid, $K = 16$; dashed, $K = 8$); dotted lines, the trained $K$.
\textbf{e}, Training time per step against serial training of the same model.
\textbf{f}, Deployment time per frame, serial, on one CPU thread; the base bar is the widened base model.}\label{fig:imubend}
\end{figure}

The two real tasks that follow keep what makes the word problems hard, an order that cannot be ignored and a
state that has to be held. They differ in which of the two the state is, composed in rotation tracking and held in
gene finding. LrcSSM in its official block does not learn either state-tracking task with the connectome, with an
accuracy of $0.095$ over the training length on $A_5$ and no seed that learns local $A_5$ (Figs.~\ref{fig:st-curves} and~\ref{fig:a5r8}), and both tasks are reported for all eight architectures. Rotations compose in order, and a model that only adds its inputs cannot recover them. On
the Blackbird dataset~\cite{blackbird} of aggressive quadrotor flight one layer reads $100$ gyroscope samples, $1$ s
at $100$ Hz, and predicts the rotation over that window (Fig.~\ref{fig:imubend}a). Three lines computed from the data
bound the task, $74.4^\circ$ on the unseen flights and $99.7^\circ$ on the seen ones for predicting no rotation,
$11.3^\circ$ and $22.9^\circ$ for adding the measured rotation vectors with an oracle bias, which is what a model
blind to order can reach, and $1.59^\circ$ and $1.91^\circ$ for integrating them in order with the same bias, the
floor of the measurement.

The synaptic delay of each unit is learned under a cap, with $K = 8$ under a cap of $32$ or $64$ steps and $K = 16$ under a cap of $16$ or $32$. In every architecture the PHC model is better than both base models, the one at its own width and the one widened
to its parameters, on both splits and in each of the four settings of $K$ and the cap (Fig.~\ref{fig:imubend}b, c). Widening the base is not what
is missing. It leaves the error where it was, and is worse than the base at its own width in five of the eight architectures on the unseen flights and in four on the seen. On the unseen flights at $K = 8$ under the cap of $32$ the margin
runs from $3.96^\circ$ against $6.85^\circ$ in D-LinOSS to $5.05^\circ$ against $61.5^\circ$ in
LinOSS-IM, and five of the eight base models are worse than the order-free sum while every PHC model in the four settings is better than
it, closing $33\%$ to $76\%$ of the distance from that sum to the floor. The change between successive iterations falls
below $10^{-6}$ after $5$ to $6$ iterations at $K = 8$ and after $9$ to $14$ at $K = 16$, both under the cap of $32$
(Fig.~\ref{fig:imubend}d), so the iteration has settled before the trained iterations run out, and the iterations beyond that
buy a more expensive step rather than a better solution. Under the cap of $16$ the same threshold is reached after
$9$ to $18$ iterations, later than the $16$ iterations of training only in LinOSS-IM. The step at $K = 8$ costs $2.0$ to $5.6$
times the step of the widened base and the step at $K = 16$ costs $3.9$ to $11.0$ times it
(Fig.~\ref{fig:imubend}e). Serial training of the same model costs more still, $2.8$ to $11.0$ times the parallel
step at $K = 8$ and $1.4$ to $5.9$ times at $K = 16$. Under the cap of $32$ the error on the unseen flights at
$K = 8$ is lower than at $K = 16$ in three of the eight architectures and higher in five, so the two values of $K$ do not order themselves (Fig.~\ref{fig:imubend}c). Deployment is serial and
costs $1.33$ to $1.77$ times the widened base of the same block
(Fig.~\ref{fig:imubend}f).

The learned synaptic delays are long, with a median of $18$ to $32$ steps at $K = 8$ and of $14$ to $23$ at $K = 16$, and in
every architecture some units sit at the cap of $32$, so the reach $K\tau$ exceeds the window and the shorter iteration is answered by a longer delay. The learned delay beats a delay fixed at one step in every architecture at both values of $K$, by $1.03$ to $9.04$ times, and at $K = 8$ beats depth in seven of the eight architectures, the exception
being S5, where eight layers give $2.42^\circ$ against $4.61^\circ$, so
neither accounts for the gap. A cap of $16$ steps already covers what a label depends on, its reach of up to $K\tau = 256$
positions being more than twice the window, and it is nonetheless worse than the cap of $32$ on the unseen flights
in seven of the eight architectures (Fig.~\ref{fig:imubend}c), by $11\%$ to $33\%$, and on the seen flights in six, by $7\%$ to $36\%$. Under the
shorter cap the median delay is $9$ to $16$ steps and $11\%$ to $72\%$ of the units sit at the cap, against $9\%$ to $38\%$ at the cap of $32$, so what bounds the delay here is the cap and not the span of the label. The same reach
can be bought with fewer iterations and a longer delay instead. At $K\tau \leq 256$ a cap of $32$ steps with $K = 8$
does about as well as or better than a cap of $16$ with $K = 16$ in all eight architectures; at $K\tau \leq 512$ the two trade places, the cap of $64$ with $K = 8$ beating the cap of $32$ with
$K = 16$ in four of the eight architectures on the unseen flights and in five on the seen
(Fig.~\ref{fig:imubend}b, c). Under the cap of $64$ the median delay is $26$ to $42$ steps and only $2\%$ to
$21\%$ of the units sit at the cap, against $18\%$ to $51\%$ at the cap of $32$ with the same $K$, so what the
model wants is a delay longer than the caps below it allow, not more iterations at a shorter one.

\subsection*{In gene finding the connectome lowers the errors of latched states}

\begin{figure}[tp]
\centering
\includegraphics[width=\textwidth]{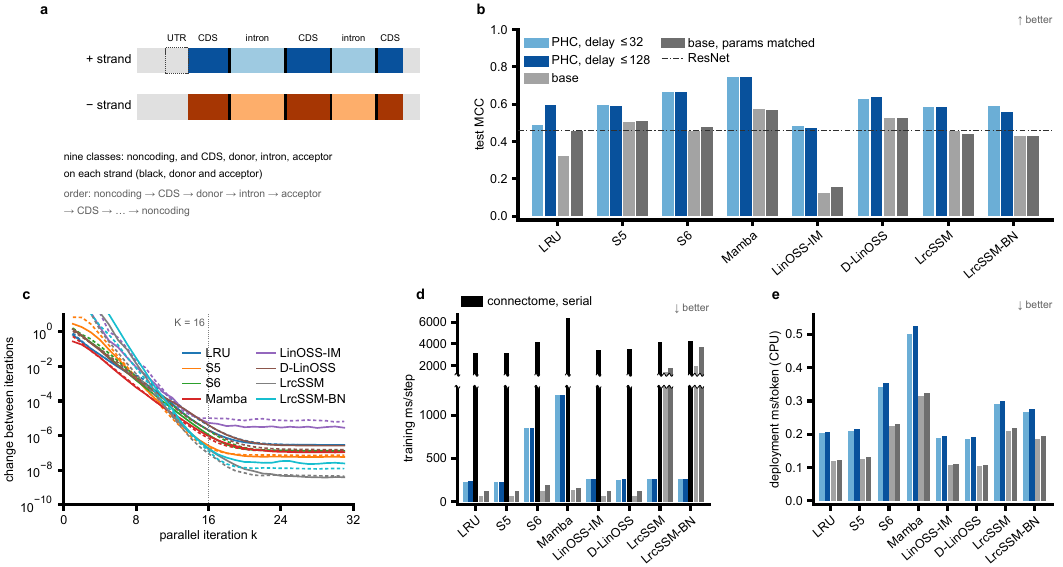}
\caption{\textbf{The connectome improves gene finding in every architecture at a training cost far below serial training.}
BEND gene finding~\cite{bend}, one bidirectional layer per model, seed $2345$. Per architecture, the PHC model with a synaptic delay learned under a cap of $32$ and of $128$ steps, trained with $K = 16$ iterations, then the base model and the base model widened to the parameters of the PHC model.
\textbf{a}, The nine classes along one gene on each strand (illustrative).
\textbf{b}, Test Matthews correlation coefficient over all positions; reference line, the ResNet trained from scratch~\cite{bend}.
\textbf{c}, Change between successive iterations on the $64$ longest test sequences (solid, cap $32$; dashed, cap $128$); dotted line, the trained $K$.
\textbf{d}, Training time per step against serial training of the same model.
\textbf{e}, Deployment time per token, serial, on one CPU thread.}\label{fig:bendprobe}
\end{figure}

In gene finding the state is of the second kind, held rather than composed. The strand of a gene and whether a
position lies in a coding segment or an intron hold over hundreds to thousands of base pairs and change only at the start of a
gene or at a splice site, which the model has to recognize from the sequence (Fig.~\ref{fig:bendprobe}a). The BEND
benchmark~\cite{bend} labels every position of sequences of $1{,}433$ to $13{,}000$ base pairs with one of nine
classes, and every model here is one bidirectional layer, the base model also widened to the number of parameters of
the PHC model (Methods).

A label here depends on the sequence over hundreds to thousands of base pairs, far beyond the $100$-sample window
of rotation tracking, so the synaptic delay is trained under the cap of $32$ steps used there and under a cap of $128$
(Methods). The connectome, with the synaptic delay learned as in rotation tracking, raises the Matthews correlation
coefficient (MCC) over all positions above the base model and above the widened base model in each of the eight architectures
and under either cap, from $0.13$ to $0.58$ for the base model to $0.47$ to $0.75$
(Fig.~\ref{fig:bendprobe}b). The delay carries the result. Fixed at one step
it leaves the connectome below the widened base model in LRU, and the learned delay is the better of the two in six of the eight architectures, by $0.02$ to $0.17$ MCC, S5 and Mamba being the exceptions. The learned delays have a median of $8$ to $24$ steps under the cap of
$32$ and of $16$ to $97$ under the cap of $128$, and some units reach either cap. The only
published model trained from scratch~\cite{bend}, like the models here, is a ResNet with about $20$ million
parameters at $0.46$, which one layer with the connectome passes in every architecture. Two published models reach higher without
being trained in that way, AUGUSTUS, a hidden Markov model that encodes the grammar of gene structure, at $0.80$, and
a convolutional network on the embeddings of a transformer with $2.5$ billion parameters pretrained on many genomes,
at $0.68$, which the connectome exceeds in Mamba, at $0.75$ under the cap of $32$ steps and $0.74$ under the cap of
$128$, although these models differ in size, training data and decoding.

With the $16$ iterations used in training the change between successive iterations on the $64$ longest test
sequences has fallen to $1 \cdot 10^{-7}$ to $1 \cdot 10^{-5}$ (Fig.~\ref{fig:bendprobe}c), so a fixed number of
iterations is enough, and the longer cap costs nothing in convergence. A training step is $4.9$ to $16.3$ times
faster than serial training of the same model
(Fig.~\ref{fig:bendprobe}d) and, in the six architectures whose step cost does not depend on the weights, $3.4$ to $9.1$
times as long as one of the base model and $1.9$ to $7.6$ times as long as one of the widened base model. In
contrast, the base models of LrcSSM and LrcSSM-BN solve their own cell by iteration, so there the step is $0.18$ and $0.13$ times that of the base model, which makes the PHC model the faster of the two to train.
Serial deployment on
one CPU thread takes, under either cap, $1.38$ to $1.83$ times as long per token as the base model and $1.33$ to $1.76$ times as long as the widened one (Fig.~\ref{fig:bendprobe}e). Little of that belongs to the synaptic delay. Against the
same model with the delay fixed at one step, timed in the same session, the cap of $32$ costs $5\%$ to $10\%$ more per token and the cap of $128$ costs $8\%$ to $13\%$ more.

\section*{Discussion}

A single layer of PHC-LRU, PHC-S5, PHC-S6, PHC-Mamba, PHC-LinOSS-IM, PHC-D-LinOSS or PHC-LrcSSM-BN tracks a non-solvable group beyond the sequences it was trained on, where depth in the same
blocks and in transformers does not, and the same advantage appears in rotation tracking and in gene finding against
base models matched in parameters. Most synapses in
a biological connectome are chemical synapses, and the neurotransmitters that cross the synaptic cleft cause a synaptic
delay. When this bio-inspired feature is applied in models, every step of the
recurrence becomes explicit, so that the scan of an existing architecture solves the layer as a nonlinear recurrent
network equal to the same model deployed serially, for any weights and with no assumption of contraction
(Theorem~\ref{thm:exact}). Thus, the cost of the MTL
iterations is paid only once, in training, while deployment can run serially without iteration.

Previous studies show that no fixed number of diagonal layers tracks a non-solvable group at every
length~\cite{illusion}, and a fixed number of iterations of the connectome is bound in the same way (Theorems~\ref{thm:expr} and~\ref{thm:fs}). Depth gives a
shortcut that fits the training length and no more~\cite{liu,listate,deletang}. Here, base models and a transformer show the same rise of $n_{90}$ with
depth, $2$ to $4$ at one layer and $12$ to $18$ at nine, which ends at the training length of $16$ rather than at the
depth available (Fig.~\ref{fig:st-curves}m). The base models of the two LrcSSM blocks do not learn the task at any depth. With a connectome in the model, one single layer learns the same word problem and extrapolates in seven
architectures, PHC-LRU and PHC-LinOSS-IM to $512$ positions, $32$ times the training length, and five others to an $n_{90}$ of $34$ to $201$, all seven on $86$k to $140$k parameters against $351$k to $839$k for the base models with nine
layers. In local $A_5$ the same single layer holds its accuracy to $65{,}536$ positions, $64$ times its training
length. The other prior route to a non-solvable group
replaces the diagonal transition with a non-diagonal one, giving up the layer the architecture is built
on~\cite{deltaproduct,rwkv7,pdssm,slice}. In this study, the connectome keeps that layer and its block.

On the unseen flights of rotation tracking five of the eight base models are worse than an order-free sum of the measured rotation vectors, which every
PHC model beats, closing $33\%$ to $76\%$ of the gap from that sum to the measurement floor. A model beaten by a sum
of its inputs has not used their order. One bidirectional layer with a connectome passes a ResNet of $20$M parameters, the only previous
model trained from scratch that learns the task~\cite{bend}, in every architecture. The gains in gene finding lie in the errors that a held
state governs, while the fraction of untranslated regions labelled as intron rises in some architectures and
transitions never seen in the training labels fall below the base model in only four of the eight. In Mamba the same layer passes,
at $0.75$ and $0.74$ MCC under the two caps against $0.68$, a convolutional network on embeddings from a
$2.5$-billion-parameter pretrained transformer, so on this task a state that is held does more than pretraining at scale.

The cost of training rises with the number of MTL iterations, since each iteration is one scan of the sequence, and
the iterations are worth their price when the number needed stays far below the length of the sequence. In gene
finding $16$ iterations serve sequences of up to $13{,}000$ nucleotides and a training step is $4.9$ to $16.3$ times
faster than serial training of the same model. Every token of the word problem changes the state, so $K = T$
iterations are needed and a step takes $1.5$ to $3.9$ times as long as serial training instead. Where the base model
is itself solved by the quasi-Newton methods that train LrcSSM~\cite{deer,elk}, the comparison turns around, a step of the PHC model in gene finding costing $0.18$ and $0.13$ times one of the base model in LrcSSM and LrcSSM-BN. Deployment does not repeat the iterations spent in training. Each position is evaluated once, where an implicit model solves again
at every position and allows $96$ to $128$ iterations per token at inference~\cite{implicit}, and the number of iterations leaves no trace in the cost of a deployed token, the synaptic delay adding $5\%$ to $13\%$ under the two caps against the same model
with the delay fixed at one step.

The groups a layer tracks follow the recurrence rather than the difficulty of the group. In the published
analysis a diagonal layer with positive real eigenvalues cannot track parity, the simplest non-trivial
group~\cite{grazzi}. Here too the connectome fails on groups simpler than the one it learns. On $\mathbb{Z}_5$, abelian,
solvable and a subgroup of $A_5$, only LRU, S6, Mamba and LrcSSM-BN extrapolate, while four architectures fit the training
length with an $n_{90}$ of $19$ to $21$, and on $A_4 \times \mathbb{Z}_5$, solvable and of the same order as $A_5$, only S6 and Mamba extrapolate. Here no bound reaches these models, whose recurrence is nonlinear, so nothing accounts for which architectures learn
these word problems. The block decides as much as the group, the same cell learning in LrcSSM-BN and nothing learning
in the official block, a difference only in choices the published description leaves open~\cite{lrcssm}. The number of iterations needed is as unpredictable, five iterations serving S6, Mamba and LinOSS-IM on local $A_5$ while LRU, S5 and
D-LinOSS need more. Therefore, each architecture needs a recipe of its own.

The evidence bears on the testing of state tracking as well. Accuracy inside the training length does not separate a
model that tracks a state from one that has fitted a shortcut, a base model with nine layers reaching $0.999$ on
$A_5$ inside that length, so a test of state tracking has to run beyond the length it was trained on.
The PHC models use no dedicated kernel, so the training cost measured for them is an upper bound, and a kernel
written for the MTL would lower it. At a lower cost the same connectome could carry existing SSMs into further
applications of state tracking, first those whose labels depend on a state that changes rarely, since a fixed number of iterations covers a bounded span at any length, and then language modelling, which is not tested here. In
conclusion, parallel training and a nonlinear recurrence need not be traded against each other, and the SSMs already
in use can regain state tracking without being redesigned.

\section*{Methods}
\subsection*{Layer, synaptic delays and Multi-Transmission Loop}

Sequences are written in bold, $\Y = (y_1, \dots, y_T)$ with $y_t \in \mathbb{R}^H$. In equation~\eqref{eq:nmi-layer}, the connectome is applied
first and its output arrives after the synaptic delay, so the connectome term is $\Gamma(y_{t-\tau}, x_{t-\tau})$ for $t > \tau$ and zero
for $t \le \tau$, even when $\Gamma(0, x) \ne 0$. The transition $A(u)$ lies in a set of matrices closed under
multiplication, with cheap products (diagonal or block diagonal), so an associative scan solves the recurrence for all
$t$. Unrolling it from $h_0 = 0$ defines the layer without its connectome,
\begin{equation}
G(\U)_t = F\Bigl(\sum_{s=1}^{t} A(u_t) \cdots A(u_{s+1})\, b(u_s),\ u_t,\ x_t\Bigr),
\end{equation}
which depends only on $u_1, \dots, u_t$. An output sequence satisfies equation~\eqref{eq:nmi-layer} exactly when it
satisfies $\Y = G(\D + \Sh\Gamma(\Y))$, and the serial model computes this solution $\Y^\star$ step by step.

\textbf{Per-unit synaptic delays.} A receiving unit $i$ may have its own synaptic delay $\tau_i \ge 1$; it then
receives $\Gamma_i(y_{t-\tau_i}, x_{t-\tau_i})$ for
$t > \tau_i$ and zero otherwise. Theorem~\ref{thm:exact} holds with $\tau = \min_i \tau_i$, and in LrcSSM with $\tau = 1$, because its cell reads its previous state through a connection of one step. In rotation tracking and
in gene finding every $\tau_i$ up to the cap of the run is learned as the argmax of one logit per step in the forward
pass, with the softmax of the logits giving the gradient in the backward pass (straight-through estimator). The logits start equal, so
$\tau_i = 1$ at initialization, and they are trained with ten times the learning rate.

\textbf{Number of iterations and convergence loss.} With $K \ge \lceil T/\tau \rceil$ iterations the iterate is the
serial solution (Theorem~\ref{thm:exact}; Algorithm~\ref{alg:phc} lists one training step), and no further loss is needed; the models on the word problems use
$K = T = 16$. With a smaller fixed $K$ the iterate approximates the solution, and when the iteration is a contraction its error falls geometrically at a rate independent of $T$. The models on local $A_5$ ($K = 5$ or $10$), on rotation tracking ($K = 8$ or $16$) and on gene finding ($K = 16$)
are trained with a convergence loss on the last iterates. With $\Delta_k$ the mean squared change of the
layer output from iterate $k$ to $k + 1$, the loss
\begin{equation}
\mathcal{L}_{\mathrm{conv}} = 800\,\frac{0.25\,\Delta_{K-2} + \Delta_{K-1}}{1.25}
\end{equation}
is added to the task loss. Validation and test of the parallel model use twice as many iterations, apart from one setting of rotation tracking (Methods, Rotation tracking), and all reported accuracies and errors of these models come from the serial model. In the implementation the first
iterate is $G(\D)$, so the iteration starts from a zero connectome input rather than from $\Y^{(0)} = 0$, which would
give $G(\D + \Sh\Gamma(0))$. The prefix property of Theorem~\ref{thm:exact} holds from any starting point, because
the first $\tau$ positions never receive a connectome input, and the iterates counted in the convergence loss are
those of the implementation.

\textbf{Connectome input.} In the six architectures with a gated-linear-unit connectome its input passes through a LayerNorm without
parameters, in all four tasks. LrcSSM and LrcSSM-BN, whose connectome already normalizes $y + x$, take no further LayerNorm. The LayerNorm is a fixed
function of $y_t$, so Theorem~\ref{thm:exact} applies unchanged.

\textbf{Deployment.} The serial model evaluates equation~\eqref{eq:nmi-layer} once per token (second part of Algorithm~\ref{alg:phc}). It keeps the
state $h_t$, the connectome values of the last $\max_i \tau_i$ steps and, for Mamba, the last inputs of its causal
convolution, all independent of $T$. Proposition~\ref{prop:singlepass} assumes that the connectome depends on the outputs only, which holds for six of the eight architectures; the connectome of LrcSSM, in either block, also reads the fixed input, and evaluating each token once then gives a variant that reads $x_t$ instead of $x_{t-1}$. Deploying a fixed iterate $\Y^{(K)}$ with
$K < \lceil T/\tau \rceil$ serially would need $K$ states and $K$ buffers, because the connectome of iterate
$k$ reads iterate $k - 1$; it is not used here.

\begin{algorithm}[t]
\caption{\textbf{A layer with a connectome in training and in deployment.} A training step computes all $T$ positions in parallel
with $K$ scans of the architecture. Deployment evaluates equation~\eqref{eq:nmi-layer} once per token with the same
parameters. With per-unit synaptic delays, unit $i$ uses $\tau_i$ in place of $\tau$ and the buffer holds the last
$\max_i \tau_i$ steps. The gradient is computed by unrolling the $K$ iterations.}
\label{alg:phc}
\begin{algorithmic}[1]
\Statex \textbf{Training step.} Input $\D = (x_1, \dots, x_T)$, synaptic delay $\tau$, number of iterations $K$.
\State $\mathbf{S} \gets 0$ \Comment{so that $\Y^{(1)} = G(\D)$}
\For{$k = 1, \dots, K$}
  \State $\Y^{(k)} \gets G(\D + \mathbf{S})$ \Comment{one scan of the architecture over all $T$ positions}
  \State $\mathbf{S} \gets \Sh\Gamma(\Y^{(k)})$ \Comment{zero for $t \le \tau$}
\EndFor
\State $\mathcal{L} \gets$ task loss of $\Y^{(K)}$, plus $\mathcal{L}_{\mathrm{conv}}$ if $K < \lceil T/\tau \rceil$
\State update the parameters with the gradient of $\mathcal{L}$
\Statex
\Statex \textbf{Deployment.} Inputs $x_1, x_2, \dots$ arrive one at a time.
\State $h_0 \gets 0$, empty buffer of length $\tau$
\For{$t = 1, 2, \dots$}
  \State $u_t \gets x_t + \Gamma(y_{t-\tau}, x_{t-\tau})$ read from the buffer, or $u_t \gets x_t$ if $t \le \tau$
  \State $h_t \gets A(u_t)\,h_{t-1} + b(u_t)$
  \State $y_t \gets F(h_t, u_t, x_t)$
  \State store $\Gamma(y_t, x_t)$ in the buffer and remove the entry of step $t - \tau$
\EndFor
\end{algorithmic}
\end{algorithm}

\subsection*{Theory}

The statements use the notation of equations~\eqref{eq:nmi-layer} and~\eqref{eq:nmi-iter}. $\Y^\star$ denotes the
output sequence of the serial model.

\begin{theorem}[Exactness with a synaptic delay]\label{thm:exact}
Let $\tau \ge 1$ and let $G$ be causal. Then $\Y^\star$ is the unique solution of $\Y = G(\D + \Sh\Gamma(\Y))$, and
the iterates of equation~\eqref{eq:nmi-iter} satisfy $y^{(k)}_t = y^\star_t$ for all $t \le k\tau$; in particular
$\Y^{(K)} = \Y^\star$ for every $K \ge \lceil T/\tau \rceil$. No Lipschitz, contraction or smoothness assumption on
$\Gamma$, $A$, $b$ or $F$ is needed. For such $K$, if $G$ and $\Gamma$ are jointly differentiable in their inputs and parameters, the gradient of any differentiable loss with respect to the parameters, taken through the $K$ unrolled iterations, equals the gradient of the serial
model under backpropagation through time. A stack of layers, solved layer by layer with the $K$-th iterate of each
layer as the input of the next, equals the serial stack if every layer uses $K \ge \lceil T/\tau \rceil$.
\end{theorem}

\begin{proposition}[Single-pass deployment has a synaptic delay]\label{prop:singlepass}
Let $\tau = 0$, and let $\Gamma$ depend on the outputs only. Consider the serial model that evaluates the
step once per token, with the connectome applied to a guess $\hat y_t$ formed from $x_{1:t}$ and $y_{1:t-1}$.
\begin{enumerate}
\item With $\hat y_t = y_{t-1}$ for $t \ge 2$, and the connectome input set to $0$ at $t = 1$, this model is the
layer of equation~\eqref{eq:nmi-layer} with the same $\Gamma$ and $\tau = 1$.
\item The single evaluation returns a solution of the step equation exactly when the step map $y_t \mapsto F(h_t, u_t, x_t)$, with $u_t = x_t + \Gamma(y_t)$ and $h_t = A(u_t)h_{t-1} +
b(u_t)$, sends the guess to that solution. If the step map is injective, this holds only if the guess already
equals it.
\item The $K$-th iterate of the MTL of the layer with $\tau = 0$ is computed serially with $K$
evaluations of the step and $K$ states per token.
\end{enumerate}
\end{proposition}

\begin{theorem}[A fixed number of iterations stays in $\mathsf{TC}^0$]\label{thm:expr}
Let $G$ be a linear state-space layer whose transition is diagonal (possibly input-dependent) or fixed and block
diagonal with blocks of constant size, combined with position-wise operations and causal convolutions of fixed
width, and let $\Gamma$ be position-wise and composed of affine maps, componentwise nonlinearities, componentwise
products and layer normalizations with a fixed floor on the variance, all computed with $O(\log T)$-bit precision in the published model~\cite{illusion}, with every scalar
nonlinearity computable in log-space uniform $\mathsf{TC}^0$ at that precision. Let $H$ and the state dimension be at most polynomial in $T$, let the first $O(\log T)$ bits of every weight be computable in logarithmic space, let the token embedding and the readout be computable in $\mathsf{TC}^0$, and let every rounding happen once, after an exact computation. Then for every fixed $K$ independent
of $T$, the map $\D \mapsto \Y^{(K)}$ is computable by a log-space uniform $\mathsf{TC}^0$ circuit architecture.
Consequently, unless $\mathsf{TC}^0 = \mathsf{NC}^1$, no such model with a fixed number of iterations solves the
word problem of a non-solvable group such as $A_5$ for all lengths $T$~\cite{barrington}.
\end{theorem}

For a finite group $\mathsf{G}$ with tokens $a_t \in \mathsf{G}$, the $K$-th iterate \emph{tracks} $\mathsf{G}$ if a
position-wise readout of $y^{(K)}_{t+\lambda}$ gives the product $a_t a_{t-1} \cdots a_1$ for all input sequences,
lengths and positions $t$, for some fixed offset $\lambda \ge 0$. A run is \emph{finite-state} if the arithmetic is exact and, over all inputs, positions and iterations $k \le K$, the states take finitely many values. The derived length
$\mathrm{dl}(\mathsf{G})$ is the length of the shortest subnormal series of $\mathsf{G}$ with abelian factors; it is
finite exactly for solvable groups.

\begin{theorem}[Fixed $K$ in finite-state runs]\label{thm:fs}
Let the transition $A(u)$ be complex diagonal (in the second sentence of part (ii), fixed and block diagonal with blocks of constant size), with $A$, $b$, $F$, $\Gamma$ and the readout arbitrary and all
synaptic delays bounded.
\begin{enumerate}
\item In a finite-state run, if the $K$-th iterate tracks $\mathsf{G}$, then $\mathrm{dl}(\mathsf{G}) \le K$.
Conversely, if $\mathrm{dl}(\mathsf{G}) \le K$, there is such a layer with all synaptic delays equal to one step
whose $K$-th iterate equals $\Y^\star$ for every $T$ and tracks $\mathsf{G}$ with $\lambda = 0$.
\item If $A(u)$ is real with positive entries (S6, Mamba), the $K$-th iterate tracks only the trivial group, for
every $K$, also without the finite-state assumption in any floating-point arithmetic with monotone rounding, when each iterate is evaluated step by step and every value stays finite. If $A$
does not depend on the input (LRU, S5, LinOSS-IM and D-LinOSS, whose fixed blocks need not be diagonalizable), the same holds for finite-state runs.
\end{enumerate}
In particular, in a finite-state run no fixed number of iterations tracks $A_5$, which is not solvable.
\end{theorem}

\subsection*{Instantiations}

The official models of the eight architectures stack blocks between a linear encoder and a readout. A block maps its input
$\tilde x_t$ to the input of the next block through a normalization, the sequence layer, a computation between
layers and a skip connection. The
sequence layer, with its input and output projections, convolutions and gates, is $G$, and its input is
$x_t = \mathrm{Norm}(\tilde x_t)$, as in the official layer. The computation between layers acts position by position
and mixes the units with weight matrices; a computation of the same form, with the same initialization and its
own parameters, is the connectome. The normalization is applied once before the iteration. After the iteration the block applies its own computation between layers to $y^\star_t$ and adds the
skip connection, so without the connectome the block is the official one.

LRU, S5, LinOSS-IM and D-LinOSS follow the code of LinOSS~\cite{linoss}, with a batch normalization without affine
parameters and a gated linear unit after the $\tanh$ approximation of GELU; S6 and Mamba follow the code of
Log-NCDE~\cite{logncde}, with a layer normalization and a gated linear unit after the exact GELU. In these six
architectures the connectome is
\begin{equation}
\Gamma(y) = (W_1 \check y + b_1) \odot \sigma(W_2 \check y + b_2), \qquad \check y = \mathrm{GELU}(y),
\end{equation}
with $2(H^2 + H)$ parameters. The transition of LRU is a fixed complex diagonal with an exponential parameterization~\cite{lru}, that of S5 one from a zero-order-hold
discretization~\cite{s5}, and
those of LinOSS-IM and D-LinOSS fixed real $2 \times 2$ blocks from implicit (IM) or implicit-explicit (IMEX)
discretizations of forced oscillators, without and with a learned damping~\cite{linoss,dlinoss}. S6 and Mamba have
the input-dependent real diagonal transition $\exp(\Delta(v_t)\Lambda)$ with positive entries~\cite{mamba}, with $v_t = u_t$ in S6 and the output of a causal convolution of $u$ in Mamba; this convolution and the projections and gate of Mamba act within a step or causally along time and belong to $G$.

LrcSSM~\cite{lrcssm} normalizes with a layer normalization without affine parameters and computes
$w_t = \mathrm{LN}(y_t + x_t)$ and $\tilde x'_t = \mathrm{MLP}(w_t) + w_t$. Its skip connection lies inside the
normalization, so the computation between layers is kept in its official form,
$\Gamma(y, x) = \mathrm{MLP}(\mathrm{LN}(y + x)) + \mathrm{LN}(y + x)$, with $x$ fixed during the iteration. Its
liquid cell depends nonlinearly on its own previous state. In the PHC model this dependence also passes through the synaptic delay, because, beside the connectome, a fixed copy of $h_{t-1}$ from the previous iterate enters the cell, a diagonal self-connection that is not learned and not part of $\Gamma$, so within an
iteration the cell is a diagonal linear scan whose coefficients come from the previous iterate. The iteration then
reaches the exact nonlinear recurrence after $T$ iterations, whatever the synaptic delay of the connectome. LrcSSM-BN, the
eighth architecture, places the same cell and connectome in a different block (Methods, LrcSSM-BN).

\subsection*{State tracking}

\textbf{Groups and data.} The word problem of a group asks at every position for the product of all tokens so far,
where the tokens are group elements drawn uniformly and independently~\cite{illusion}. The groups are $A_5$, which is not
solvable; $A_4 \times \mathbb{Z}_5$, which is solvable and has the same order, $60$; its factor $A_4$, of order $12$;
and the cyclic group $\mathbb{Z}_5$. The models are trained on sequences of length $16$; the validation set has $10{,}000$
and the test set $50{,}000$ sequences of length $512$.

\textbf{Models.} The base model of each architecture is one official block between a token embedding and a linear readout
at every position, with $H = 128$ units and state size $N = 16$. The PHC model adds the connectome with
$\tau = 1$ to this block, with a LayerNorm without parameters on the input of the connectome, and is trained with
$K = T = 16$ iterations, so by Theorem~\ref{thm:exact} the trained function is the serial model, and the gradient,
computed by unrolling the $16$ iterations, is that of backpropagation through time; no convergence loss is used. The liquid cell of LrcSSM is trained both in its official block and in LrcSSM-BN (Methods, LrcSSM-BN). The multi-layer base
models stack three, six or nine blocks of the architecture between the same embedding and readout, with the same width.
The transformer control is a causal pre-norm decoder with width $128$, four heads, a feed-forward width of $512$ and no
dropout, with one, three, six or nine layers and rotary position embedding~\cite{roformer} on queries and keys, which
has no parameters and is defined at every length.

\textbf{Training and selection.} The loss is the cross-entropy at every position. Training uses Adam with a constant
learning rate and no weight decay, gradients clipped at a global norm of $1$, and batches of $512$ sequences, without a
length curriculum. Dropout is applied at the positions of the official block of each architecture, at rate $0.05$ in LRU, S5,
LinOSS-IM and D-LinOSS and $0.1$ in S6 and Mamba; the official block of LrcSSM has no dropout. Every $1{,}000$ steps the
serial model is evaluated on the first $2{,}000$ sequences of the validation set; the checkpoint with the best validation
accuracy over all $512$ positions is kept, and training stops after $10$ evaluations in which neither this accuracy
nor the accuracy at position $16$ improves, or after $200{,}000$ steps. If the loss becomes non-finite, training resumes
from the older of the last two snapshots, taken every $500$ steps, with new batches. Every model is trained with seeds
$2345$, $3456$ and $4567$ at a learning rate of $10^{-3}$, and S5, LinOSS-IM, D-LinOSS, LrcSSM-BN, the PHC model of LrcSSM on $A_5$, the multi-layer base models and the transformer also at $10^{-4}$. Each figure shows the seed and learning rate
with the best validation accuracy over all $512$ positions, ties broken by the validation accuracy at position $16$; test data are not used for any choice. Reporting the best seed follows published practice, where the maximum
over seeds is the better indication of whether an architecture can learn the algorithm at all~\cite{deletang} and
the best of several seeds is also what is reported~\cite{liu,grazzi,pdssm,shakerinava}; three seeds are used on the
word problem of $S_5$ and the best of them reported~\cite{grazzi}. Because the validation sequences are longer than the training sequences, this
selection uses information beyond the training length, in the same way for the PHC model and its base model. Test
accuracies use the serial model on all $50{,}000$ test sequences.

\textbf{Metrics.} The accuracy at position $t$ is the fraction of test sequences whose prediction at $t$ is correct.
$n_{90}$ is the largest $n$ such that the accuracy at every position $1$ to $n$ is at least $0.9$, the published
threshold~\cite{illusion,fprnn}. Therefore, a single position below $0.9$ ends the prefix, which makes $n_{90}$ the
conservative reading of how far a model holds. The longest prefix whose mean accuracy is at least $0.9$ is longer, by a
factor of up to $2.0$ in the models that learn, and by more where a model dips below $0.9$ at an early position and
recovers. A model is counted as extrapolating when its $n_{90}$ is at least twice the training length.

\textbf{Local $A_5$.} The token set of $A_5$ is extended by a reset token. After a reset the product starts again from the
identity, and the label at the reset is the identity. The number of elements between two resets is drawn uniformly from
$1$ to $8$, so the label depends on at most the last eight elements, and the resets make up $2/11$ of the tokens. The
training set has $100{,}000$ sequences of length $1{,}024$, the validation set $10{,}000$ and the test set $50{,}000$
sequences of length $4{,}096$, and a long test set $500$ sequences of length $65{,}536$. Models have $H = 128$ and
$N = 16$ ($32$ for S5) and are trained with batches of $32$ sequences, a learning rate of $10^{-3}$ and seeds $2345$,
$3456$ and $4567$, otherwise as above. The PHC model uses $K = 5$ or $K = 10$ iterations, computed and differentiated
by unrolling, and the convergence loss of the section on the layer on its last iterates; the iterates used in validation are twice as many. The base
models stack one, two, four or eight blocks. Every $1{,}000$ steps the serial model is evaluated on $500$ validation
sequences, and training stops after $10$ evaluations without improvement or after $200{,}000$ steps. LrcSSM and LrcSSM-BN are trained with $K = 10$ only. The transformer
control of the word problems is trained in the same way with one, two, four or eight layers, at learning rates of
$10^{-3}$ and $10^{-4}$. A model learns the task when its test accuracy over all positions
is at least $0.999$, and the best seed of every configuration is also tested on the long test set, with the mean accuracy in the blocks of positions $1$--$512$, $513$--$4{,}096$, $4{,}097$--$16{,}384$ and $16{,}385$--$65{,}536$.
At length $20{,}000$, LRU is trained in the same way on $20{,}000$ sequences, validated on $1{,}000$ and tested on
$10{,}000$ sequences of length $80{,}000$.

\subsection*{LrcSSM-BN}

The published description states neither the normalization of the block input, nor the encoder,
nor the readout, nor the initialization, and only its code fixes them~\cite{lrcssm}. LrcSSM-BN keeps the cell, the connectome
$\mathrm{MLP}(w) + w$ with $w = \mathrm{LN}(y + x)$ and the encoder of that code, and takes the other three choices
from the block that LRU, S5, LinOSS-IM and D-LinOSS use (Fig.~\ref{fig:arch}d), namely batch normalization on the
block input in place of per-token layer normalization, a readout of one linear layer in place of two, and the
initialization of S5. Dropout is $0$. These choices stay within the published description~\cite{lrcssm}, and the
layer, the connectome and the synaptic delay of one step on the cell's own previous state are unchanged, so
Theorem~\ref{thm:exact} applies as in the official block. LrcSSM-BN is used in all four tasks. On the word problems it is trained on all four groups, and on $A_5$ also without
the connectome with one to nine layers (the panels LrcSSM-BN of Fig.~\ref{fig:st-curves}).

\subsection*{Rotation tracking}

\textbf{Data.} The Blackbird dataset~\cite{blackbird} records aggressive indoor quadrotor flight along repeated
trajectory shapes flown at several maximum speeds. The splits are the time intervals written into the published
preparation code~\cite{imo}, all of them flown with the yaw held forward. Five flights, clover at $5$ m\,s$^{-1}$,
halfMoon at $4$, star at $5$, egg at $8$ and winter at $4$, are each cut in time into a test interval, a validation
interval and a training interval, in that order along the flight, giving the split called seen; five further flights,
ampersand at $2$, sid at $5$, oval at $4$, sphinx at $4$ and bentDice at $3$, are used only for testing and give the
split called unseen, whose mean maximum speed is $3.6$ m\,s$^{-1}$ against $5.2$ for the training intervals. These five flights were added to the
benchmark by a later study~\cite{airio}. The
input is the gyroscope alone, three channels in the body frame at $100$ Hz, and the accelerometer is not used.

\textbf{Task and error.} A window is $100$ consecutive samples, $1$ s. The target is the relative rotation
$\Delta R \in SO(3)$ of the body over the window, computed from the ground-truth poses of the dataset, and the model
predicts $\widehat{\Delta R}$ through a six-dimensional rotation representation from its state at the last sample of
the window. The layer is not restricted to the window. It runs over a crop of $1{,}000$ samples in training and over
each flight in one pass at validation and test, so the window bounds what the target depends on rather than what the
layer reads. The error of a
window is the geodesic distance $\lVert\log(\widehat{\Delta R}^{\mathsf{T}}\Delta R)\rVert$ in degrees and the error of
a split is the mean over its windows, $6{,}103$ windows in the seen split, $8{,}617$ in the unseen split and $9{,}172$
in the validation split. The ground truth is sampled on its own clock, so its poses are interpolated to the sample
times of the inertial measurement unit with Slerp, and windows whose ground truth is not covered on both ends are dropped.

\textbf{Reference lines.} Three quantities computed from the data, and not learned, place the error of a model. The
first, $E_\mathrm{identity}$, is the error of always predicting no rotation, which is the magnitude of the rotation
the window actually contains. The second, $E_\mathrm{sum}$, subtracts from each sample the constant bias that is
optimal for that flight and sums the resulting rotation vectors over the window, treating the window as a sum and so
ignoring the order of the samples. The third, $E_\mathrm{int}$, uses the same optimal bias but composes the
per-sample rotations in order through the exponential map, which is the best a reading of this gyroscope can do. Therefore, it is the floor of the task. Their values are $99.7^\circ$, $22.9^\circ$ and $1.91^\circ$ on the seen split
and $74.4^\circ$, $11.3^\circ$ and $1.59^\circ$ on the unseen split.

\textbf{Models.} Every model is one layer of an architecture, $H = 128$ and $N = 16$, in the blocks of the state-tracking
models, with a linear encoder of the three input channels and a readout that maps the state at a position to the
prediction for the window that ends at that position, so that one pass over a crop supervises every window it
contains. The base model is the same layer without the connectome; the widened
base model raises $H$ to the width that matches the number of trainable parameters of the PHC model of the same
architecture. In the PHC model each unit learns its own synaptic delay, initialized at one step and trained with a learning
rate ten times that of the other parameters, under a cap of $32$ steps; the reported delays are read from the trained
model. Two further settings repeat it with the cap changed and every other setting held, at $K = 16$ with the cap
lowered to $16$ steps and at $K = 8$ with it raised to $64$. Each is paired with a setting of the same reach $K\tau$,
$256$ for the first pair and $512$ for the second (Fig.~\ref{fig:imubend}b, c).

\textbf{Training and selection.} Training draws random crops of $1{,}000$ samples from the training intervals and
takes every window inside a crop, in batches of $64$ crops, with Adam at a learning rate of $10^{-3}$ and gradients
clipped at a global norm of $1$, for $40{,}000$ steps. Three augmentations come from the inertial literature, Gaussian noise on the gyroscope~\cite{brossard}, here with a standard deviation of $8 \cdot 10^{-5}$ rad\,s$^{-1}$, the random crop itself~\cite{zhangimu}, and a constant bias, which that work considers and does not use, drawn uniformly with a magnitude of $10^{-3}$ rad\,s$^{-1}$ per crop. A fourth, described below, resamples the crop in time. The loss is the Huber geodesic error with a parameter of
$0.005$ rad~\cite{brossard}, averaged over the positions of the crop that have a full window behind them, plus the
convergence loss for the PHC model. The model is evaluated on the validation split every
$500$ steps with the serial model, and the step with the lowest validation error is the one reported; the
augmentations are applied to training only, so validation and test always read the recorded trace.

\textbf{Evaluation.} The reported error of every model is that of the serial model, which runs the layer one sample at
a time. The parallel model is trained with $K = 8$ or $K = 16$ iterations and evaluated with twice as many, or with $64$ iterations in the setting with $K = 8$ and the cap of $64$, and
the change between successive iterations is reported from that evaluation. Because the reported error is that of the
serial model, the evaluation $K$ enters no reported number, and the runs under the two numbers of evaluation iterations used during development, $32$ and $64$, reproduce each other bit for bit on both test splits. Each model is trained with seed $2345$ on one H200 GPU.

\textbf{Deviations.} Four points depart from the protocols of the inertial literature and are listed here rather than
left to be inferred. First, the fourth augmentation resamples a crop in time, replacing $\omega(t)$ by
$s\,\omega(st)$ with $s$ drawn log-uniformly from $[0.5, 2]$ and the ground truth reinterpolated on the resampled
clock before $\Delta R$ is recomputed; no inertial orientation network uses this augmentation, and because
compressing time subsamples the gyroscope it also widens the noise, which on a fixed crop raises $E_\mathrm{int}$
from $1.48^\circ$ at $s = 1$ to $2.78^\circ$ at $s = 2$. It is applied to training only, so it enters no reported error. Second, the combination of this dataset with a fixed
window relative rotation error is new, although the dataset~\cite{blackbird, imo} and the
metric~\cite{brossard, zhangimu} each come from the literature. Third, training draws random crops where
the published code~\cite{airio} slides a window with a stride of three, and uses batches of $64$ crops where
it uses $128$.
Fourth, the parallel iteration is trained as a convergence protocol and not as an exact solution, and in one setting,
LinOSS-IM under the cap of $16$, the change between iterations falls below $10^{-6}$ only after $18$ iterations on the test flights
against the $16$ used in training.

\subsection*{Gene finding}

\textbf{Data.} The gene-finding task of BEND~\cite{bend} labels every nucleotide of a genomic sequence with one of nine classes, namely coding sequence (CDS), donor site, intron and acceptor site on each strand, and noncoding. The training, validation and test
splits of the benchmark have $4{,}783$, $597$ and $597$ sequences of $1{,}433$ to $13{,}000$ nucleotides. The tokens
are A, C, G, T and N.

\textbf{Models.} Every model is one bidirectional layer between a linear encoder of the one-hot nucleotides and a
readout. Two blocks of the same architecture, with separate weights, read the encoded sequence forward and backward; the
backward block reads each sequence reversed within its own length, so it never starts on padding. The two outputs are
concatenated and mapped to the nine classes by two linear maps. The blocks are those of the state-tracking models, with
$H = 128$ and $N = 16$ ($32$ for S5) and batch statistics that exclude padding.
In the PHC model each direction has its own connectome, and the two directions meet only at the output
of the layer, so each direction is a serial model and the bidirectional model is evaluated by running each direction
serially. Each unit of the connectome learns its own synaptic delay as in rotation tracking, initialized at one step
and trained with a learning rate ten times that of the other parameters, under a cap of $32$ or $128$ steps; both
caps are trained with $K = 16$ iterations. The two caps follow the distance over which a label depends on the
sequence. One iteration carries the connectome $\tau$ positions back, so $K$ iterations reach $K\tau$ positions, and the
parallel solution is exact once that reach covers the sequence (Theorem~\ref{thm:exact}). However, what a cap has to
cover is the shorter distance over which a label depends on the input. In rotation tracking a label depends on the $100$ samples that its window spans,
so the cap of $32$ gives a reach of up to $512$ positions at $K = 16$, five times that span. In gene
finding a label depends on the structure of the gene around it. In the annotation of the test set the distance
between adjacent splice sites has a median of $169$ base pairs and a ninetieth percentile of $1{,}515$, an intron
spanning $407$ and $2{,}296$ and the coding segment between two introns $120$ and $206$, inside sequences of
$1{,}433$ to $13{,}000$ positions. A cap of $32$ allows a reach of $512$ positions at $K = 16$, which covers $74\%$
of the pairs of adjacent splice sites, so the delay is trained under a cap of $128$ as well, which allows $2{,}048$
and covers $93\%$. These are the spans the caps allow. The model with the delay fixed at one step uses $K = 16$. The base model is the same wrapper without the connectome. The widened base model raises $H$ to the width that
matches the number of trainable parameters of the PHC model of the same architecture.

\textbf{Training and selection.} The loss is the cross-entropy over the nine classes at every nucleotide, without class
weights, plus the convergence loss for the PHC model, summed over the two directions. Training uses Adam with a learning
rate of $10^{-3}$, gradients clipped at a global norm of $1$ and batches of $16$ sequences padded to the longest in the
batch, for at most $100$ epochs. After every epoch the Matthews correlation coefficient (MCC) over all nucleotides of
the validation split is computed, from the serial model for the PHC model, and the checkpoint with the best value is
kept; training stops after $20$ epochs without improvement. If the loss becomes non-finite, training resumes from the last snapshot, taken every $500$ steps; this happened once, in the base model of D-LinOSS. Each setting is reported for one seed, $2345$, as the benchmark reports one run per model~\cite{bend}.

\textbf{Metrics.} All metrics are computed on the test split from the per-nucleotide argmax of the serial model,
without decoding. The MCC is taken over the nine classes and all nucleotides. The size of the ResNet~\cite{bend}, about $20$ million parameters, is counted from its published code,
since the paper does not state it.  A sequence is on the correct strand
when most of its nucleotides predicted as genic carry the strand of its true genic labels; a sequence without predicted
genic nucleotides counts as wrong. A transition between two adjacent predicted labels is illegal when it never occurs in
the training labels, and illegal transitions are counted per kilobase. Untranslated regions are the noncoding positions
inside the annotated transcript, and the fraction of them predicted as intron of the strand of the gene is reported. A donor or acceptor site is
found when the predicted class at the same position is the true class, and F1 is computed over all sites of both
strands. The change between iterations in Fig.~\ref{fig:bendprobe}c is the mean
squared change of the layer output from
iterate $k$ to $k + 1$, averaged over the two directions, on the $64$ longest test sequences.

\subsection*{Exactness check}

Theorem~\ref{thm:exact} and Proposition~\ref{prop:singlepass} are checked in double precision on one layer of each
architecture with its connectome, the official initialization, $H = 16$, $T = 64$ and a batch of $4$ sequences of standard
normal inputs. LrcSSM and LrcSSM-BN give the same layer with its connectome, parameter for parameter, their blocks
differing only outside it, and the run of LrcSSM-BN reproduces that of LrcSSM field for field. The output of the connectome is multiplied by a gain $q$
that sets the loop strength. For
$\tau \in \{1, 2, 4\}$ every iterate is compared with the serial model, and the gradient after
$\lceil T/\tau \rceil$ iterations with its gradient under backpropagation through time. A stress test
covers gains from $0.25$ to $32$, input amplitudes $1$ and $3$ and three draws of the weights.

With a synaptic delay, the iterate after $\lceil T/\tau \rceil$ iterations differs from the serial model by at most $1.2 \cdot 10^{-13}$ of the largest output in the stress test at gains $0.5$ to $4$ ($\tau = 1$ and $4$), and agrees with it to $10^{-12}$ relative to the largest output for every architecture and synaptic delay at gains up to $4$, and for $\tau = 1$ and $4$ also at gain $8$, and
the gradient with respect to all parameters and
the input agrees to a relative $2.2 \cdot 10^{-13}$. The exact prefix grows by at least $\tau$ positions per iteration, apart from rounding errors at or above the threshold of $10^{-12}$ at large gains, and except in LrcSSM (Methods, Instantiations). There the theorem guarantees only one position per iteration for $\tau = 2$ and $4$, and exactness and the gradient only after $T$ iterations; in this test with random weights its error also falls geometrically and reaches rounding level by iteration $\lceil T/\tau \rceil$, which is a property of these weights and not a consequence of the theorem. At gains $16$ and $32$ rounding errors
are amplified in S6 and Mamba, to at most $2.6 \cdot 10^{-8}$ relative. For the selected PHC models of the word problem of $A_5$ at training length $16$, a batch of $512$ training
sequences in full single precision on an H200 GPU gives a loss of the parallel model with $K = 16$ within a relative
$5.5 \cdot 10^{-6}$ of that of the serial model, and gradients within a relative $3.6 \cdot 10^{-5}$ of those of
backpropagation through time of the serial model, in all eight architectures. This check runs the whole model
rather than the layer, so LrcSSM and LrcSSM-BN, whose blocks differ outside it, are run separately here.

\subsection*{Cost measurements}

\textbf{Training.} Training steps are timed on one H200 GPU in JAX, each model in its own process, as the median of
$30$ steps after compilation and warm-up steps. The base model
of either LrcSSM block solves its own cell by iteration, and the number of inner iterations depends on the weights,
so a median at one checkpoint is not its step cost; in gene finding the base models of LrcSSM and LrcSSM-BN, the widened ones included, are reported as the
mean over every step of their training run instead. For the models of fixed step cost in the same block the two
measurements agree to within $1\%$. Serial training
means the same model with the connectome, evaluated position by position with a scan over time and differentiated by
backpropagation through time, in the same code and without a dedicated kernel. On the word problems the batch has
$512$ sequences of length $16$; on local $A_5$, $32$ sequences of length $1{,}024$
or $20{,}000$ (Fig.~\ref{fig:a5r8}m); in gene finding, $30$ batches of
$16$ training sequences of $10{,}240$ to $13{,}312$ padded positions, both directions included (Fig.~\ref{fig:bendprobe}d). In rotation tracking the seven models of every architecture, serial training included, are timed on one node at their
trained checkpoints, the base models of LrcSSM and LrcSSM-BN among them, with batches of $64$ crops of $1{,}000$ samples
(Fig.~\ref{fig:imubend}e).

\textbf{Deployment.} Deployment is timed on one core of an Intel Xeon Platinum 8480C with one thread in PyTorch, at batch
size $1$ in single precision, as the median of five passes over one sequence after a warm-up of $16$ tokens. Every
model runs only the arithmetic of its official block. The base model has no connectome terms, and the PHC model with
$\tau \ge 1$ evaluates each token once. The trained models are timed on the first $512$ positions of a test
sequence of the word problem (Fig.~\ref{fig:st-curves}n), on the first $4{,}096$ positions of a test sequence of the local task
(Fig.~\ref{fig:a5r8}n) and on the first $4{,}096$ nucleotides of the first test sequence of gene finding
(Fig.~\ref{fig:bendprobe}e), where a token costs the forward block, the backward block and the readout and the serial
model holds the synaptic history of both directions, $8{,}512$ to $14{,}080$ floating-point numbers under the cap of
$32$ and $33{,}088$ to $38{,}656$ under the cap of $128$, against $320$ to $5{,}888$ with the synaptic delay fixed at one
step. In rotation
tracking the token is one frame of the gyroscope and the trained models are timed on the first $2{,}048$ frames of
the longest unseen flight (Fig.~\ref{fig:imubend}f); the serial model of that task holds the synaptic history of its
cap, so its state is $4{,}240$ to $7{,}040$ floating-point numbers against $16$ to $2{,}907$ for the widened base model of
the same block. The transformer
uses a key-value cache. In Fig.~\ref{fig:bendprobe}e the three delay settings of every architecture, the two caps and the
delay fixed at one step, were timed together in one process on one node, and the base model and the widened base
model together in a second such process on another node of the same kind. The model with the delay fixed at one step
was timed in both and differs between them by at most $1.9\%$ in every architecture, which bounds what the two sessions
contribute to the comparison.

\subsection*{Statistics and reporting}

On the word problems and on local $A_5$ every setting is trained with three seeds, and the figures show the seed and
learning rate with the best validation accuracy; test data are not used for any choice. A result is reported per
architecture and never averaged over architectures or seeds. In rotation tracking and gene finding every setting is trained once, with seed $2345$. No statistical tests are used. Training times per step are measured on a dedicated
GPU (Cost measurements); training times of whole runs are indicative, because several runs shared a node.

\subsection*{Use of large language models}
During the preparation of this work, the author used Claude (Anthropic) and Gemini (Google) for assistance with
manuscript editing and code development. The author reviewed and verified all outputs and takes full responsibility
for the content of this work.

\section*{Data availability}
The word problems are synthetic and are generated as described in Methods. The datasets used in the other tasks are publicly available, namely the Blackbird dataset~\cite{blackbird} and the gene-finding task of BEND~\cite{bend}.

\section*{Acknowledgements}
Computations were performed on the high-performance computing facility of National Yang Ming Chiao Tung University.

\section*{Funding}
P.-H.C. discloses support for the research of this work from the National Science and Technology Council, Taiwan
[grant numbers NSTC 114-2634-F-A49-006, NSTC 115-2320-B-A49-046-MY3 and NSTC 114-2321-B-A49-014].

\section*{Competing interests}
National Yang Ming Chiao Tung University has filed patent applications on the PHC framework, with P.-H.C. as inventor.
The author declares no other competing interests.

\end{document}